\documentclass[5p,twocolumn]{elsarticle}

\usepackage{amsmath,amssymb}
\usepackage{microtype}
\usepackage{hyperref}

\journal{Physics Letters B}

\begin{document}

\begin{frontmatter}

\title{Sea quark content of nucleons: Flavour distribution asymmetry
or isospin symmetry breaking?}

\author{Bo-Qiang Ma}

\address{Center of Theoretical Physics, China Center of Advanced Science
and Technology (World Laboratory), Beijing, China, and \\Institute of High
Energy Physics, Academia Sinica, P.O. Box 918(4), Beijing 100039, China}

\begin{abstract}
It is shown that the violation of the Gottfried sum rule could be due to the flavour distribution asymmetry in the sea of nucleons while preserving the isospin symmetry between the proton and the neutron, or alternatively, due to the isospin symmetry breaking between the proton and the neutron while preserving the flavour distribution symmetry in the sea
of nucleons. A new sum is suggested to distinguish between the two possible explanations.
\end{abstract}

\end{frontmatter}

It has been a well established fact that nucleons are composite systems of
quark--gluons, from more than two decades of experimental and theoretical
work on deep inelastic lepton--nucleon scattering. The bulk of the momentum
distributions among quarks, anti-quarks and gluons of nucleons is known to a
rather high accuracy at present. However, the explicit flavour and spin
distributions among quarks, anti-quarks and gluons are by no means clear,
reflected by the vast investigations on the proton spin content~\cite{ma1991} inspired
by the violation of the Ellis--Jaffe sum rule~\cite{ellis1974} found by the European
Muon Collaboration (EMC)~\cite{ashman1988,ashman1989} and by the most recent interests in the
flavour distributions in the sea of nucleons~\cite{preparata1991,kumano1991a,kumano1991b,kumano1991c,henley1990,signal1991,stern1991,levelt1991,ellis1991}, motivated by the
violation of the Gottfried sum rule~\cite{gottfried1967}, reported by the New Muon
Collaboration (NMC)~\cite{amaudruz1991}. The breakdown of a certain sum rule may imply
some unjustified assumptions and approximations in our previous
understanding of nucleons or some mechanisms not considered previously. The
purpose of this paper is to analyse the implications and consequences from
the violation of the Gottfried sum rule in the understanding of the sea
quark content of nucleons.

It will be shown that the violation of the Gottfried sum rule could be due
to the flavour distribution asymmetry in the sea of nucleons while
preserving the isospin symmetry between the proton and the neutron, or to
the isospin symmetry breaking between the proton and the neutron while
preserving the flavour distribution symmetry in the sea of nucleons, or to
the mixed effect from both flavour distribution asymmetry and isospin
symmetry breaking. A new sum is proposed to discriminate between these
possible explanations.

The Gottfried sum~\cite{gottfried1967} is defined as
$S_G=\int_0^1(F_2^p-F_2^n)\,dx/x$, which, when expressed in terms of quark
momentum distributions $q_i^N(x)$, should read
\begin{equation}
S_G=\int_0^1\sum_i e_i^2\bigl[q_i^p(x)+\bar q_i^p(x)-q_i^n(x)-\bar q_i^n(x)\bigr]\,dx,
\tag{1}
\end{equation}
where $e_i$ is the charge of a quark of flavour $i$ and $q_i^N(x)$ is the
quark distribution in the nucleon $N$. Separating the quark distribution
into valence ($V$) and sea ($Q$ for quark and $A$ for antiquark)
components,
\begin{align}
\int_0^1 q_i^N(x)\,dx&=\int_0^1[V_i^N(x)+Q_i^N(x)]\,dx=V_i^N+Q_i^N, \tag{2a}\\
\int_0^1 \bar q_i^N(x)\,dx&=\int_0^1 A_i^N(x)\,dx=A_i^N, \tag{2b}
\end{align}
one has the following sum rules from the flavour number conservation:
\begin{equation}
\begin{aligned}
&V_u^p=V_u^n=2;\quad V_d^p=V_d^n=1;\quad Q_u^p=A_u^p;\\
&Q_d^p=A_d^p;\quad Q_u^n=A_u^n;\quad Q_d^n=A_d^n,
\end{aligned}
\tag{3}
\end{equation}
from which one obtains, considering only $u$ and $d$ quark contributions,
\begin{equation}
S_G=\frac13+\frac{2}{9}\bigl(4A_u^p+A_d^p-4A_u^n-A_d^n\bigr).
\tag{4}
\end{equation}

The isospin symmetry between the proton and the neutron implies
\begin{equation}
A_u^p=A_d^n=\int_0^1 \bar u(x)\,dx,\qquad
A_d^p=A_u^n=\int_0^1 \bar d(x)\,dx,
\tag{5}
\end{equation}
from which eq.~(4) reduces to
\begin{equation}
S_G=\frac13+\frac{2}{3}\int_0^1[\bar u(x)-\bar d(x)]\,dx.
\tag{6}
\end{equation}
If the flavour distribution symmetry in the sea, i.e., $\bar u(x)=\bar d(x)$,
is further assumed, one arrives at the Gottfried sum rule
\begin{equation}
S_G=\frac13.
\tag{7}
\end{equation}

It has been known for some years that the Gottfried sum $S_G$ is distinctly
less than $1/3$ from earlier experimental data, and it has been proposed by
Field and Feynman in 1977~\cite{field1977} that this may indicate $\bar u<\bar d$,
arising from more suppression of $u\bar u$ pairs than $d\bar d$ pairs due to
the excess of a $u$ valence quark in the proton, from the Pauli exclusion
principle. Unfortunately, large experimental errors had rendered the earlier
experimental results insignificant until recently the NMC~\cite{amaudruz1991} reported a
much improved result:
\begin{equation}
S_G=0.240\pm0.016.
\tag{8}
\end{equation}

Preparata, Ratcliffe and Soffer (PRS)~\cite{preparata1991} claimed that this smaller NMC
result implies ``a strong isospin violation in the proton sea''. What PRS
imply, by ``isospin violation'', is essentially an excess of $d\bar d$ over
$u\bar u$ by combining eq.~(6) and eq.~(8):
\begin{equation}
\int_0^1[\bar u(x)-\bar d(x)]\,dx=-0.140\pm0.024.
\tag{9}
\end{equation}

Several works on the flavour distributions in the sea of protons by Kumano
and Londergan~\cite{kumano1991a,kumano1991b,kumano1991c}, Henley and Miller~\cite{henley1990}, and also other groups~\cite{signal1991,stern1991}, have
used pionic contribution (e.g., excess of $p\to n+\pi^+$ over
$p\to\Delta^{++}+\pi^-$, or excess of $\pi^+$ over $\pi^-$) to evaluate the
excess of $d\bar d$ over $u\bar u$. There are also some other works that
attribute the smaller NMC result to unjustified $x\to0$
extrapolation~\cite{martin1990} or to a small admixture of vector diquarks~\cite{anselmino1991}.

The smaller NMC result could have an alternative explanation as the
isospin symmetry breaking between the proton and the neutron while
preserving symmetric flavour sea in the proton and in the neutron. By
assuming flavour symmetry in the sea,
\begin{equation}
A_u^p=A_d^p=O_q^p,\qquad A_u^n=A_d^n=O_q^n,
\tag{10}
\end{equation}
we obtain, from eq.~(4),
\begin{equation}
S_G=\frac13+\frac{10}{9}(O_q^p-O_q^n).
\tag{11}
\end{equation}
Thus, $S_G$ being less than $1/3$ may imply that there are more sea quarks
in the neutron than in the proton.

The effect from isospin symmetry breaking, originated from the mass and
charge difference between the $u$ and $d$ quarks, is expected to be
small~\cite{gottfried1967}. This may be true kinematically in high energy processes where
the underlying subprocesses are between quark--quark and lepton--quark,
providing that the quark mass is well below the QCD scale. However, one
could not exclude the possibility that the difference between the $u$ and $d$
quarks indeed shows up in the sea quark distributions, whose explicit forms
should be calculated non-perturbatively from the underlying theory of QCD.
From another point of view, the isospin symmetry breaking effect is by no
means negligible from the most recent measurement of the isospin violation
quantity $A_n-A_p$ for spin-dependent $n$--$p$ elastic scattering at
$E_n=183$~MeV~\cite{knutson1991}, and from a number of other phenomena~\cite{miller1990}. There are
also suggestions that the neutron should have a stronger pionic contribution
than the proton in a relativistic light-cone quark model preserving
SU(3)~symmetry~\cite{konen1990,dziembowski1988}, and that the Ellis--Jaffe sum rule violation may be
caused by the flavour SU(3) symmetry breaking between baryons~\cite{lipkin1988,stern1989,gensini1990,schaefer1988}.
Therefore we need to consider the possibility that the isospin symmetry
breaking between the proton and the neutron may have some contribution to
the violation of the Gottfried sum rule.

If the discrepancy between the NMC result and the Gottfried sum rule is
entirely due to the isospin symmetry breaking, we have, by combining
eq.~(8) and eq.~(11),
\begin{equation}
O_q^p-O_q^n=-0.084\pm0.014,
\tag{12}
\end{equation}
which, when interpreted in terms of pionic contributions, means a
difference between the number of pions in the proton and that in the
neutron,
\begin{equation}
N_\pi^p-N_\pi^n=O_q^p-O_q^n.
\tag{13}
\end{equation}
Eq.~(12) implies an isospin asymmetry of more than $8\%$. There are no
experiments that indicate a so large asymmetry; most of them give about
$1\%$ violation~\cite{miller1990}. In the real world, neither the isospin symmetry
between the proton and the neutron nor the flavour distribution symmetry in
the sea of nucleons should hold exactly; thus a value of $S_G$ smaller than
$1/3$ may be due to the combined effect from the two mechanisms. We
introduce a new sum, defined by
\begin{equation}
S=\int_0^1[\tilde F_2^p(x)-\tilde F_2^n(x)]\,dx/x,
\tag{14}
\end{equation}
where
\begin{equation}
\begin{aligned}
\tilde F_2^p(x)&=\tfrac12[F_2^{\nu p}(x)+F_2^{\bar\nu p}(x)],\\
\tilde F_2^n(x)&=\tfrac12[F_2^{\nu n}(x)+F_2^{\bar\nu n}(x)],
\end{aligned}
\tag{15}
\end{equation}
to specify to what extent the violation of the Gottfried sum rule is caused
by the flavour distribution asymmetry and by the isospin symmetry breaking.
In the quark--parton model, the sum~(14) should be expressed as
\begin{equation}
S=\int_0^1\sum_i\bigl[q_i^p(x)+\bar q_i^p(x)-q_i^n(x)-\bar q_i^n(x)\bigr]\,dx.
\tag{16}
\end{equation}
Thus one arrives, using eq.~(3), at
\begin{equation}
S=2(A_u^p+A_d^p-A_u^n-A_d^n).
\tag{17}
\end{equation}
If the violation of the Gottfried sum rule is entirely due to the flavour
asymmetry in the sea, we have, from eq.~(5),
\begin{equation}
S=0.
\tag{18}
\end{equation}

If the violation of the Gottfried sum rule is entirely due to the isospin
symmetry breaking between the proton and the neutron, we have, from
eq.~(10) and eq.~(12),
\begin{equation}
S=4(O_q^p-O_q^n)=-0.336\pm0.058,
\tag{19}
\end{equation}
which significantly differs from eq.~(18). The sum~(14) should range from $0$
to $-0.336$ if the violation of the Gottfried sum rule is due to the
combined effect from flavour distribution asymmetry and isospin symmetry
breaking. Thus a reliable experimental measure of the sum~(14) will provide
a viable method to diagnose the roles played by the flavour distribution
asymmetry and by the isospin symmetry breaking in the violation of the
Gottfried sum rule, respectively.

The Adler sum rule (ASR)~\cite{adler1966}, defined by
\begin{equation}
S_A=\int_0^1[F_2^{\nu p}(x)-F_2^{\nu n}(x)]\,dx/2x=1,
\tag{20}
\end{equation}
and the Gross--Llewellyn Smith sum rule (GLSSR)~\cite{gross1969}, defined by
\begin{equation}
\begin{aligned}
S_{\mathrm{GLS}}&=\int_0^1 F_3(x)\,dx=\tfrac12\int_0^1[F_3^\nu(x)+F_3^{\bar\nu}(x)]\,dx\\
&=3(1-\alpha_s/\pi),
\end{aligned}
\tag{21}
\end{equation}
where
\begin{equation}
\begin{aligned}
F_3^\nu(x)&=\tfrac12[F_3^{\nu p}(x)+F_3^{\nu n}(x)],\\
F_3^{\bar\nu}(x)&=\tfrac12[F_3^{\bar\nu p}(x)+F_3^{\bar\nu n}(x)],
\end{aligned}
\tag{22}
\end{equation}
should read, in the quark--parton model,
\begin{equation}
\int_0^1[u^p(x)-d^p(x)-\bar u^p(x)+\bar d^p(x)]\,dx=1,
\tag{20$'$}
\end{equation}
and
\begin{equation}
\tfrac12\int_0^1\sum_i[q_i^p(x)+q_i^n(x)-\bar q_i^p(x)-\bar q_i^n(x)]\,dx
=3(1-\alpha_s/\pi).
\tag{21$'$}
\end{equation}
Both the two sum rules hold by requiring only the flavour number
conservation, thus they do not gain contributions from the flavour
distribution asymmetry in the sea or from the isospin symmetry breaking
between the proton and the neutron.

Caution should be paid to the definitions since in previous literature the
isospin symmetry between the proton and the neutron was assumed to reduce
the number of independent structure functions. A different definition of
$S_A$ or $S_{\mathrm{GLS}}$ may alter the above analysis. For example, a
definition of $S_{\mathrm{GLS}}$ by
\begin{equation}
S_{\mathrm{GLS}}=\tfrac12\int_0^1[F_3^{\nu p}(x)+F_3^{\nu n}(x)]\,dx
\tag{21a}
\end{equation}
will make the GLSSR hold by requiring, besides flavour number conservation,
whether there is flavour distribution symmetry in the sea of nucleons or
isospin symmetry between the proton and the neutron. The same is also true
for another definition of $S_{\mathrm{GLS}}$ by
\begin{equation}
S_{\mathrm{GLS}}=\tfrac12\int_0^1[F_3^{\bar\nu p}(x)+F_3^{\bar\nu n}(x)]\,dx.
\tag{21b}
\end{equation}
However, a different definition of $S_A$, such as by
\begin{equation}
S_A=\int_0^1[F_2^{\nu n}(x)-F_2^{\nu p}(x)]\,dx/2x,
\tag{20a}
\end{equation}
or by
\begin{equation}
S_A=\int_0^1[F_2^{\bar\nu p}(x)-F_2^{\bar\nu n}(x)]\,dx/2x,
\tag{20b}
\end{equation}
will invalidate the ASR in the case of isospin symmetry breaking. In fact one
may also use the Adler-type sum~(20a) or~(20b), instead of~(14), to measure
the roles played by the flavour distribution asymmetry and by the isospin
symmetry breaking.

Bearing the above considerations in mind, we must make clear which
structure function is actually measured in a specific experimental
procedure. The average structure function $F_3(x)$ used in previous GLSSR
analysis~\cite{berge1991,voss1990} was obtained from the difference between neutrino and
antineutrino cross-sections on an isoscalar target, thus the $S_{\mathrm{GLS}}$
was defined as~(21). In the light of the unclear and poor determination of
the ASR~\cite{preparata1991,allasia1985}, we suggest that improved experimental investigation of both
the Adler sum~(20) and the sum~(14) be performed to make the situation
clear. Though the number of independent structure functions has been
increased, measurements of the two sums may not be very difficult since the
structure functions used in eq.~(14) and eq.~(20) can be extracted from
neutrino and antineutrino cross-section data on protons and deuterons by
using such relations like $d\sigma/dx|_{y\to0}=(G^2/2\pi)xF_2(x)$ as
indicated in ref.~\cite{close1979} or from other data analyzing procedures with some
reasonable assumptions. It is necessary to point out that other sums
similar to~(14), such as
\begin{equation}
S'=\int_0^1[F_3^{\nu p}(x)+F_3^{\bar\nu p}(x)-F_3^{\nu n}(x)-F_3^{\bar\nu n}(x)]\,dx,
\tag{23}
\end{equation}
or a combination of~(14) and~(23) relating directly to neutrino and
antineutrino cross-section data on protons and deuterons, may also be chosen
as a new sum to distinguish between the flavour distribution asymmetry and
the isospin symmetry breaking.

In summary, it was indicated in this paper that the violation of the
Gottfried sum rule could be due to the flavour distribution asymmetry in the
sea of nucleons while preserving the isospin symmetry between the proton and
the neutron, or alternatively, due to the isospin symmetry breaking between
the proton and the neutron while preserving the flavour distribution
symmetry in the sea of nucleons. A sum which is able to specify to what
extent the violation of the Gottfried sum rule is caused by the above two
respective mechanisms, was suggested.

\bibliography{plb92_refs}

\end{document}